\documentclass[twocolumn]{aastex701}
\usepackage{CJK}
\usepackage{multirow}

\begin{document}
\begin{CJK*}{UTF8}{gbsn}
\title{The 1.4 $\mu$m Absorption Feature in X-ray-selected AGN and LRDs: Establishing a Stellar-population Baseline
}

\author[0009-0006-4990-7529]{Yixiao Liu}
\affiliation{Chinese Academy of Sciences South America Center for Astronomy (CASSACA), National Astronomical Observatories(NAOC),
20A Datun Road, Beijing 100012, China}
\affiliation{School of Astronomy and Space Science, University of Chinese Academy of Sciences, Beijing 101408, China}
\email{liuyixiao@nao.cas.cn}

\author[0000-0002-4985-3819]{Roberto Maiolino}
\affiliation{Kavli Institute for Cosmology, University of Cambridge, Madingley Road, Cambridge CB3 0HA, UK}
\affiliation{Cavendish Laboratory, University of Cambridge, 19 JJ Thomson Avenue, Cambridge CB3 0HE, UK}
\affiliation{Department of Physics and Astronomy, University College London, Gower Street, London WC1E 6BT, UK}
\email{rm665@cam.ac.uk}

\author[0000-0002-7928-416X]{Y. Sophia Dai}
\affiliation{Chinese Academy of Sciences South America Center for Astronomy (CASSACA), National Astronomical Observatories(NAOC),
20A Datun Road, Beijing 100012, China}
\email{ydai@nao.cas.cn}

\author[0000-0002-5104-8245]{Pierluigi Rinaldi}
\affiliation{Department of Astronomy, The University of Texas at Austin, Austin, TX 78712, USA}
\affiliation{Cosmic Frontier Center, The University of Texas at Austin, Austin, TX 78712, USA}
\email{}

\author[0000-0003-1586-2378]{L. G. Dahmer-Hahn}
\affiliation{Shanghai Astronomical Observatory, CAS, 80 Nandan Road, Shanghai 200030, P. R. China}
\affiliation{Institute of Cosmology and Gravitation, University of Portsmouth, 1-8 Burnaby Road, Portsmouth PO1 3FX, UK}
\email{luisgdh@shao.ac.cn}

\author[0000-0001-7711-3677]{Claudia Maraston}
\affiliation{Institute of Cosmology and Gravitation, University of Portsmouth, 1-8 Burnaby Road, Portsmouth PO1 3FX, UK}
\email{}

\author[0009-0009-8105-4564]{Qiao Duan}
\affiliation{Kavli Institute for Cosmology, University of Cambridge, Madingley Road, Cambridge CB3 0HA, UK}
\affiliation{Cavendish Laboratory, University of Cambridge, 19 JJ Thomson Avenue, Cambridge CB3 0HE, UK}
\email{qd231@cam.ac.uk}

\author[0000-0001-6511-8745]{Jia-Sheng Huang}
\affiliation{Chinese Academy of Sciences South America Center for Astronomy (CASSACA), National Astronomical Observatories(NAOC),
20A Datun Road, Beijing 100012, China}
\affiliation{Harvard-Smithsonian Center for Astrophysics, 60 Garden Street, Cambridge, MA, 02215, USA}
\email{jhuang@bao.ac.cn}

\begin{abstract}
We search for the broad rest-frame $1.4\,\mu{\rm m}$ absorption feature, ascribed to water, CN, and other molecular transitions, in a JWST/NIRSpec PRISM sample of 126 X-ray-selected Active Galactic Nucleus (AGN) at $0.3<z<2.3$. 
The measured Equivalent Widths (EWs) span a broad range ($-20 < W_{1.4}< 90$\,\AA) and correlate strongly with $D_n4000$, with a median EW reaching $W_{1.4}\sim60$--$70$\,\AA\ among sources with the strongest optical breaks.  
Simple stellar-population (SSP) models are sufficient to reproduce both the characteristic absorption strength and the broad spectral profile observed in the X-ray-selected sample.
We further compare the X-ray-selected sample with a set of quiescent galaxies. 
These stellar-dominated systems exhibit similar absorption strengths and spectral shapes, supporting a predominant stellar origin for the feature and establishing an empirical characteristic value of $W_{1.4}\sim60$--$70$\,\AA. 
We apply the same measurement to five published intermediate redshift Little Red Dots (LRDs) with rest-frame coverage of the $1.4\,\mu{\rm m}$ feature. 
Three of them show no significant absorption feature.
The remaining two LRDs
appear affected by instrumental artifacts or systematics from data reduction.
Based on the X-ray AGN, SSP, and quiescent galaxies, we conclude that the $1.4\,\mu{\rm m}$ absorption is a feature predominantly associated with evolved stellar populations in X-ray AGN hosts, providing insights into the evolutionary stage of these AGN. 
Current LRD spectra do not provide robust evidence for absorption that requires an additional exceptionally cool envelope, beyond ordinary stellar populations or a standard AGN continuum.
\end{abstract}



\section{Introduction}

The rest-frame near-infrared (NIR) spectra of galaxies provide important constraints on stellar populations and their star-formation histories (SFHs), particularly through the absorption features of cool, evolved stars that contribute strongly to the NIR light. 
Thermally pulsating asymptotic giant branch (TP-AGB) stars, for example, can dominate the NIR emission of intermediate-age populations ($\sim0.2$--$2$\,Gyr) \citep[e.g.,][]{Maraston05, Maraston06, Tonini09, Martins13,Salaris14}, contributing up to $\sim80\%$ of the K-band luminosity in some stellar-population models \citep[e.g.,][]{Maraston98,Maraston05}. These NIR signatures offer a complementary probe of recent star-formation and quenching histories, beyond constraints from optical spectroscopy and broadband SED fitting. This is increasingly important following the discovery of massive quiescent galaxies at very early cosmic epochs, which challenge our understanding of rapid stellar mass assembly and quenching \citep[e.g.,][]{Carnall23,Glazebrook24}. Yet the contribution of TP-AGB stars remains highly uncertain, with different stellar-population synthesis models predicting different NIR spectra and, consequently, inferred stellar ages and masses \citep[e.g.,][]{Maraston06,ConroyGunn10,Zibetti13,Pastorelli20}. Direct NIR spectroscopy is therefore important. This wavelength region has historically been difficult to study from the ground because of strong atmospheric absorption. Now with JWST/NIRSpec, rest-frame NIR spectroscopy of distant galaxies has become increasingly accessible.
Recent JWST/NIRSpec observations of high-redshift quiescent and post-starburst galaxies have demonstrated the diagnostic potential of NIR absorption features, provided growing evidence for TP-AGB contributions in intermediate-age populations, and highlighted the remaining challenges for current stellar-population models in reproducing all NIR spectral features simultaneously \citep[e.g.,][]{Lu25,Lu26,Bevacqua25}.

The most prominent stellar features in the NIR include broad molecular absorption bands from CO, CN, TiO, H$_2$O, and other species, formed in the atmospheres of cool stars \citep[e.g.,][]{LanconWood00,Riffel15}. H$_2$O absorption is strongly temperature-sensitive, becoming prominent in very cool stellar atmospheres (roughly $T_{\rm eff}\lesssim3000$--3500\,K, e.g., \citealt{Jones94, LanconWood00, Rayner2009}) and providing a potential diagnostic of low-temperature components. A strong H$_2$O band lies around $1.4\,\mu{\rm m}$, where CN and other molecular features can also contribute to the broad spectral depression \citep[e.g.,][]{Riffel15}. 

This $1.4\,\mu{\rm m}$ feature has recently gained additional relevance in the study of Little Red Dots (LRDs), a population of compact high-redshift sources discovered with JWST whose physical nature remains debated. They typically exhibit blue rest-frame UV continua and much redder optical continua, while broad Balmer emission lines in many sources indicate the presence of accreting black holes \citep[e.g.,][]{Matthee24,Greene24,Kocevski25,Juodzbalis24,Geris2026LRDsLBDs}, while deep Balmer absorption lines and non-stellar Balmer breaks indicate the presence of dense gas along the line of sight \citep{InayoshiMaiolino25,Juodzbalis24,Ji2025QSO1,Naidu25,deGraaff25a,Juodzvalis2026abscens}. 
Proposed explanations for their red optical continua range from dust-reddened AGN emission and stellar contributions
to intrinsically cool, optically thick gas surrounding accreting black holes \citep[e.g.,][]{Madau2026,Ramos-Almeida2026,catone_2026,Kido2025lrdatm,InayoshiHo26}. The latter scenarios have been motivated in part by the approximately thermal, modified-blackbody-like continua observed in some LRDs, suggesting characteristic temperatures of a few thousand kelvin \citep[e.g.,][]{Kido2025lrdatm, deGraaff26}. Molecular absorption offers a potential diagnostic of such cool material. Recently, \citet{Wang2026} reported broad absorption around $1.4\,\mu{\rm m}$ in two LRDs at $2<z<3$, attributing the feature primarily to H$_2$O rather than CN and suggesting that it is associated with a cool component ($T\lesssim3000$\,K) contributing to their observed continua.

The interpretation of such absorption requires a reference for the contribution from ordinary stellar populations. Cool evolved stars themselves produce CN and H$_2$O features, whose integrated strengths depend on age, metallicity, and the treatment of evolved stellar phases in population-synthesis models \citep[e.g.,][]{Maraston05,Maraston06,Riffel15,Riffel19,Lu25}. Establishing the range of absorption strengths and spectral shapes in more ordinary galaxies is necessary to assess whether the LRD features are genuinely exceptional.

Clearly,
it is also important to understand whether such an absorption feature is present and, if so, how common and how deep, in the normal (X-ray luminous) population of AGN. Exploring this feature in the normal population of AGN can shed light on their host galaxies, and on the possible connections with LRDs.

Motivated by these questions, we investigate the rest-frame $1.4\,\mu{\rm m}$ absorption in 126 X-ray-selected AGN at $0.3<z<2.3$ observed with JWST/NIRSpec PRISM. X-ray selection identifies nuclear activity independently of the UV--optical continuum shape, providing a comparison population for the LRDs and including a broad range of host-galaxy properties. We quantify the absorption strength using the equivalent width (EW), $W_{1.4}$, and examine its relations with the $4000$\,\AA\ break strength and X-ray luminosity. We compare the measurements with stellar-population models and quiescent galaxies to investigate whether ordinary stars can reproduce the observed feature, then apply the same method to published low-redshift LRDs. Our aim is to establish an empirical reference for the $1.4\,\mu{\rm m}$ absorption in galaxies hosting AGN and assess its implications for interpreting unusually cool components in LRDs.

The paper is organized as follows. Section~\ref{sec:data} describes the sample and measurements. Section~\ref{sec:results} presents the observed relations and stacked spectra. Section~\ref{sec:stellar} discusses the stellar-population interpretation and possible AGN dilution. Section~\ref{sec:lrd_comparison} presents the comparison with published LRDs. Our conclusions are summarized in Section~\ref{sec:summary}.
Throughout, we adopt a $\rm \Lambda$-dominated flat cosmology with $\rm H_0 = 70\,km\,s^{-1}\,Mpc^{-1}$, and $\rm \Omega_m = 0.3$.

\section{Sample and measurements} \label{sec:data}

\subsection{X-ray sample and comparison sample} \label{subsec:sample}
We construct an X-ray-selected AGN sample by cross-matching the archival Chandra X-ray source catalogs (\citealt{Luo17}, \citealt{Xue16}, \citealt{Civano16}, \citealt{Kocevski18}, \citealt{Nandra15}) with the DJA v4 JWST/NIRSpec spectroscopic catalog \footnote{https://dawn-cph.github.io/dja/spectroscopy/nirspec/} in five well-observed fields: CDF-S, CDF-N, UDS, COSMOS, and AEGIS. To improve the reliability of the associations, we account for systematic astrometric offsets between the X-ray and JWST catalogs using NIRCam sources and visually inspect the optical-to-NIR images to identify possible mismatches. The matching radii are determined from the positional uncertainties reported in the respective X-ray catalogs.
We use the NIRSpec/PRISM spectra only, which are accessible for most of the matched targets, provide the broad wavelength coverage, and ensure a homogeneous spectral data set.
Spectra are taken from the DJA archive, with reduction details described in \citet{Heintz25} and \citet{deGraaff25b}. 
We restrict the sample to $0.3<z<2.3$ to ensure sufficient rest-frame wavelength coverage up to approximately 1.7\,$\mu m$ for reliable continuum fitting and absorption measurements. The final sample contains 126 sources.

For an empirical stellar-population comparison, we select quiescent-galaxy candidates from the JADES DR5 stellar population catalog of \citet{Duan26} in GOODS-S and GOODS-N fields, covered by the CDF-S and CDF-N X-ray surveys. This catalog uses the \texttt{Prospector} SED modeling code \citep{johnson2021}. The model includes 18 parameters describing redshift, stellar mass, star formation history, stellar and gas-phase metallicities, dust attenuation and emission, and AGN emission. We require a \texttt{Prospector}-derived 100-Myr-averaged specific star-formation rate of $\log(\mathrm{sSFR}_{100}/\mathrm{yr}^{-1})<-10$, a redshift of $0.3<z<2.3$, and \texttt{sn10}$>3$ from the DJA NIRSpec catalog, where \texttt{sn10} denotes the 10th-percentile spectral S/N. The 20 selected galaxies show no prominent emission lines in their NIRSpec spectra. Five have cataloged X-ray detections and are already included in our X-ray-selected sample. The remaining 15 lie within the Chandra survey footprints but have no cataloged X-ray detections and form our quiescent comparison sample.
We additionally include the published high-S/N NIRSpec spectrum of the quiescent galaxy D36123 at $z=1.082$ from \citet{Lu25} as an independent stellar-population reference.

\subsection{The absorption index $W_{1.4}$} \label{subsec:abs_index}

The absorption feature that we focus on in this work is broad.
We define an EW, $W_{1.4}$, to quantify the broad absorption depression over a fixed rest-frame wavelength interval.
The continuum is estimated over the wavelength range 1--1.75\,\micron. We mask two intervals containing potential emission (1.08--1.15\,\micron\ for He I+Pa$\gamma$ and 1.24--1.30\,\micron\ for [Fe II]+Pa$\beta$), together with the candidate absorption feature at 1.35--1.50\,\micron.
We fit a quadratic polynomial to recover the overall continuum shape and divide the observed spectrum by this fit to obtain a continuum-normalized spectrum.
The absorption strength $W_{1.4}$ is numerically integrated across the feature window:
\begin{equation}\label{eq:ew}
 W_{1.4} = 10^4
 \int_{1.35}^{1.50}
 \left[1-\frac{f_\lambda(\lambda)}{C(\lambda)}\right]
 \,\mathrm{d}\lambda \quad [\text{\AA}],
\end{equation}
where $C(\lambda)$ is the model continuum and positive values denote absorption.

For each object, we generate 400 Monte Carlo realizations. In each realization, we perturb the spectrum according to the reported pixel noise and randomly mask 20\% of the continuum pixels, thereby incorporating sensitivity to both spectral noise and continuum fitting into the measurement uncertainty, but do not include systematic uncertainties associated with spectral reduction or calibration.

The resolving power of NIRSpec/PRISM varies substantially with observed wavelength, resulting in different effective rest-frame resolutions across our redshift range. At rest-frame 1.4$\,\mu m$, the resolving power increases from approximately $R\approx40$ at $z=0.3$ to $R\approx200$ at $z = 2.3$. Our primary measurements are performed directly on the extracted PRISM spectra without additional resolution homogenization.
To assess the impact of this variation, we repeat the measurements after degrading the spectra to a common resolution. We adopt the wavelength-dependent PRISM resolving-power curve provided by STScI \footnote{https://jwst-docs.stsci.edu/jwst-near-infrared-spectrograph/nirspec-instrumentation/nirspec-dispersers-and-filters} and construct a common target resolution from the lowest nominal resolving power among the sample at each rest-frame wavelength. Each spectrum is then additionally smoothed with a wavelength-dependent Gaussian kernel to match this target resolution. The resulting differences are quantified in Section~\ref{subsec:relations}.

\subsection{Comparison quantities} \label{subsec:comparison}

We use two additional quantities for comparison: $D_n4000$ and $L_X$. They provide empirical diagnostics of the stellar population and AGN activity, respectively.

\noindent\textit{$\bullet\ D_n4000$} ---
We follow the conventional definition \citep{Balogh1999,Kauffmann2003}, measuring the ratio of the mean flux densities in the 4000--4100\,\AA\ and 3850--3950\,\AA\ windows directly from the NIRSpec spectra.
We require at least two finite pixels in each sideband, yielding valid measurements for 89 sources. We use $D_n4000$ as an empirical indicator of the prominence and maturity (and metallicity) of the stellar population. Attenuation and a smooth, diluting AGN continuum can also affect the measured break, so the observed $D_n4000$ is not a purely stellar quantity.
The narrow wavelength windows defining $D_n$4000 make this index potentially more sensitive to spectral resolution than the broad $W_{1.4}$ feature. We therefore include $D_n$4000 in the same resolution-homogenization test described in the last section, repeating its measurement on the additionally smoothed spectra. The impact on the individual measurements and on the $W_{1.4}$-$D_n$4000 correlation is also discussed in Section~\ref{subsec:relations}.
Independent stellar-population estimates from \texttt{Prospector} show qualitatively consistent trends and are presented in Appendix \ref{app:prospector}.

\noindent\textit{$\bullet\ L_X$} ---
The X-ray luminosities are based on the archival Chandra catalogs used for the initial cross-match (CDF-S: \citealt{Luo17}; CDF-N: \citealt{Xue16}; COSMOS: \citealt{Civano16, Marchesi16}; UDS: \citealt{Kocevski18}; AEGIS: \citealt{Nandra15, Buchner15}).
We take the absorption-corrected luminosity reported by each catalog, rescale it to the NIRSpec redshift, and convert it to a common rest-frame 2--10 keV band assuming a power law with photon index $\Gamma=1.8$ when a band conversion is required. The quoted luminosity uncertainties propagate only the reported observed-flux uncertainty and are therefore lower limits, not including uncertainty in the absorption correction, photon index, or X-ray spectral model. Some input catalogs used photometric redshifts that differ from the NIRSpec measurements. For analyses involving $L_X$, we retain only sources for which the catalog and NIRSpec redshifts agree to within $z_{\rm cat}-z_{\rm NIRSpec}/(1+z_{\rm NIRSpec})<0.05$, and exclude one X-ray upper limit. This leaves 91 sources.


\section{Results} \label{sec:results}

\begin{figure*} 
\centering
\includegraphics[width=0.8\textwidth]{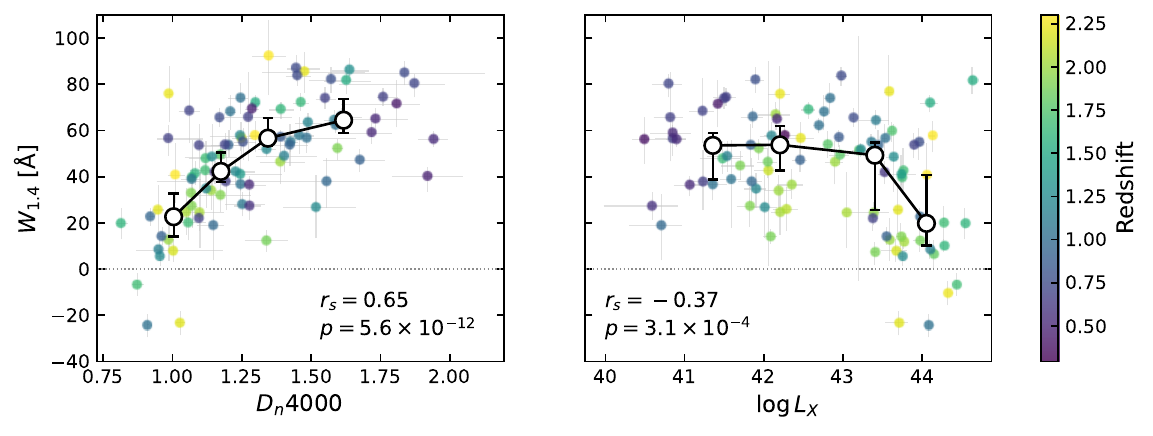}
\caption{
Dependence of the absorption index $W_{1.4}$ on host- and AGN-related observables.
The left panel shows $W_{1.4}$ as a function of $D_n4000$, while the right panel shows its dependence on the intrinsic X-ray luminosity at rest-frame 2--10 keV.
Individual sources are color-coded by redshift.
Large open markers show the median values in four equal-count bins, with error bars indicating the 5th and 95th percentiles from bootstrap resampling.
The Spearman rank correlation coefficient and corresponding $p$-value are given in each panel.
\label{fig:relations}}
\end{figure*}

\subsection{Relations between $W_{1.4}$ and host/AGN diagnostics}\label{subsec:relations}

In this section, we examine the correlations between the measured absorption strength and the host- and AGN-related properties. 
Correlations are quantified using the Spearman rank coefficient $r_s$, which is based on the ranks of two variables. 
Partial Spearman correlations are used to control for the contribution of a third variable. Taking redshift dependence as an example, the partial correlation is calculated as the Pearson correlation between the residuals of the rank-transformed variables after regressing out the ranked redshift.

Figure~\ref{fig:relations} compares the measured absorption strength $W_{1.4}$ with $D_n4000$ and X-ray luminosity. The strongest trend is with $D_n4000$, for which we find $r_s=0.65$ ($p=5.6\times10^{-12}$). Sources with $D_n4000\simeq1$ generally show weak absorption, while the median $W_{1.4}$ increases toward $\sim60$--$70$\,\AA\ at $D_n4000\gtrsim1.5$. 
The correlation remains strong after controlling for redshift ($r_{s,\rm partial}=0.61$, $p=2.0\times10^{-10}$), indicating that it is not driven by the redshift distribution of the sample.
We assess the sensitivity of the measured indices and their correlation to the wavelength-dependent PRISM resolution using the homogenized spectra described in Section~\ref{subsec:abs_index}. For the 88 sources satisfying the wavelength-coverage requirements, the median absolute changes are 2.9 \AA\ in $W_{1.4}$ and 0.029 in $D_n4000$, with 90th-percentile changes of 7.4 \AA\ and 0.122, respectively, within the common uncertainties of each measurement. Although the changes in $D_n4000$ show dependence on redshift, the $W_{1.4}$-$D_n4000$ correlation remains essentially unchanged, with the Spearman coefficient changing from $r_s = 0.640$ to 0.634, demonstrating that the observed trend is not driven by the resolution variation across the sample. We therefore retain the measurements from the original extracted spectra for the main analysis.

A weaker but significant anti-correlation is seen with X-ray luminosity, with $r_s=-0.37$ ($p=3.1\times10^{-4}$). 
However, $D_n4000$ and $L_X$ are themselves anti-correlated ($r_s=-0.42$). Using the common subsample with valid measurements of all three quantities, the $W_{1.4}$--$D_n4000$ relation remains strong after controlling for $L_X$ ($r_{s,\rm partial}=0.61$, $p=2.0\times10^{-8}$), whereas the $W_{1.4}$--$L_X$ relation disappears after controlling for $D_n4000$ ($r_{s,\rm partial}=-0.06$, $p=0.60$). The same conclusion is obtained when additionally controlling for redshift.
The apparent dependence on $L_X$ therefore primarily reflects its covariance with $D_n4000$, while the association between $W_{1.4}$ and the host spectral properties remains independently significant.

We will see that the correlation between $W_{1.4}$ and $D_n4000$ is most likely interpreted as both of them arising from evolved stellar populations. The mild anti-correlation between $L_X$ and $D_n4000$, which also reflects in the mild anti-correlation with $W_{1.4}$ may  originate from the AGN continuum starting to contribute, hence diluting these stellar features. This would also explain why in the $W_{1.4}$ vs $L_X$ diagram the decrease in $W_{1.4}$ is not a simple smooth anti-correlation, but a rather sharp drop at the highest X-ray luminosities. This will be discussed further in Section~\ref{subsec:agn_dilution}.

\begin{figure*} 
\centering
\includegraphics[width=0.7\textwidth]{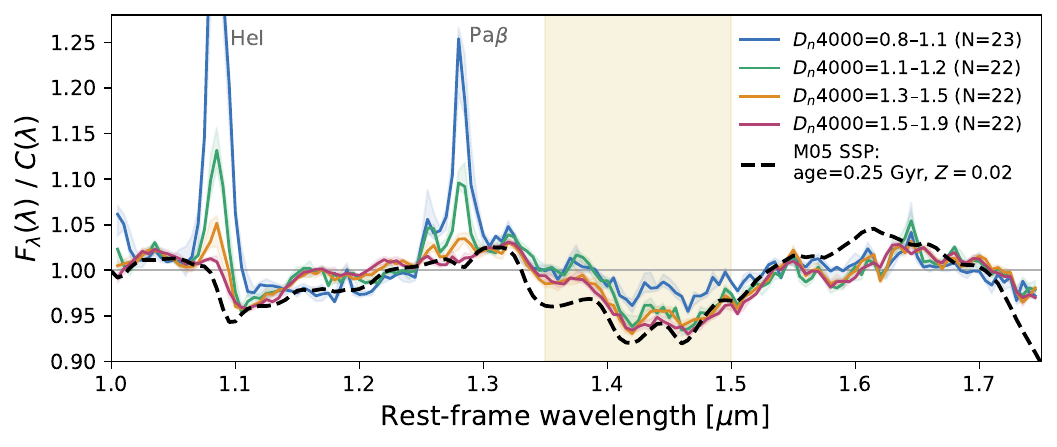}
\caption{
Median continuum-normalized spectra in four equal-count bins of $D_n4000$.
Each spectrum is divided by the clipped polynomial continuum used in the $W_{1.4}$ measurement and interpolated onto a common rest-frame wavelength grid before stacking.
Solid curves show the median stacks, while the shaded regions indicate the 16th--84th percentile ranges estimated from bootstrap realizations.
The yellow shaded band marks the wavelength interval used to measure the $1.4\,\mu{\rm m}$ absorption strength.
The dashed black curve shows a representative M05 SSP spectrum (age $=0.25$ Gyr, $Z=0.02$), processed in the same way for comparison.
Prominent residual emission features (which were masked during continuum fitting) are labeled.
The broad depression around $1.4\,\mu{\rm m}$ becomes progressively stronger toward larger $D_n4000$, consistent with the trend measured for individual sources in Figure~\ref{fig:relations}.
\label{fig:stack}}
\end{figure*}

\subsection{Stacks binned by $D_n4000$}\label{sec:stacking}

To visualize the broad, low-contrast feature without allowing a small number of high-S/N spectra to dominate, we divide the 89 objects with valid $D_n4000$ measurements into four equal-count bins.
For each source, we divide the spectrum by the same clipped polynomial continuum used to define $W_{1.4}$ in Section~\ref{subsec:abs_index}, and linearly interpolate the normalized spectrum onto a common rest-frame wavelength grid.
We then construct a median stack after applying a $5\sigma$ clipping procedure.
Uncertainties are estimated from the 16th--84th percentile range of 500 bootstrap realizations.

Figure~\ref{fig:stack} shows the resulting stacks.
The broad depression around $1.4\,\mu{\rm m}$ is visible in all but the lowest-$D_n4000$ bin and becomes stronger toward larger $D_n4000$.
The $W_{1.4}$ values measured directly from the stacked spectra are consistent with the median values of the corresponding bins in the left panel of Figure~\ref{fig:relations}.

\begin{figure} 
\centering
\includegraphics[width=0.46\textwidth]{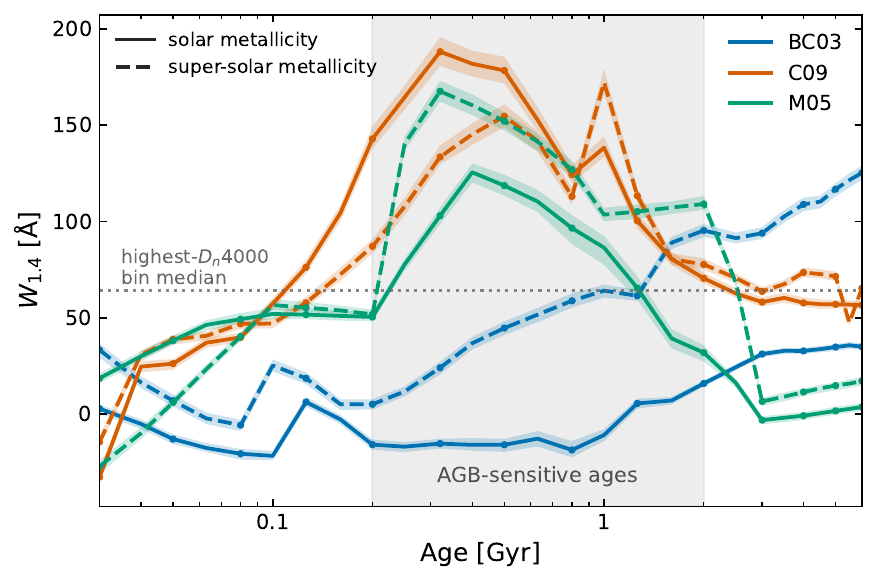}
\caption{
Predicted $1.4\,\mu{\rm m}$ absorption strength, $W_{1.4}$, as a function of SSP age for the BC03 (blue), C09 (orange), and M05 (green) models. Solid and dashed curves denote solar and super-solar metallicities, respectively. All spectra shown here have $A_V=0$ and were measured using the same polynomial-continuum fitting, wavelength masks, and $W_{1.4}$ definition adopted for the observed sample. The narrow shaded regions around the lines show the 16th--84th percentile measurement range and do not include the systematic uncertainty of the SSP models. 
The grey region marks the approximate 0.2--2\,Gyr interval over which luminous AGB stars are supposed to contribute strongly to the integrated NIR spectrum.
The horizontal dotted line indicates the median $W_{1.4}$ of the highest-$D_{\rm n}4000$ bin in the observed sample. All three SSP families can reproduce this characteristic strength in some part of their parameter space, but the inferred age and metallicity are strongly model dependent.
\label{fig:ssp}}
\end{figure}

\begin{figure*} 
\centering
\includegraphics[width=0.9\textwidth]{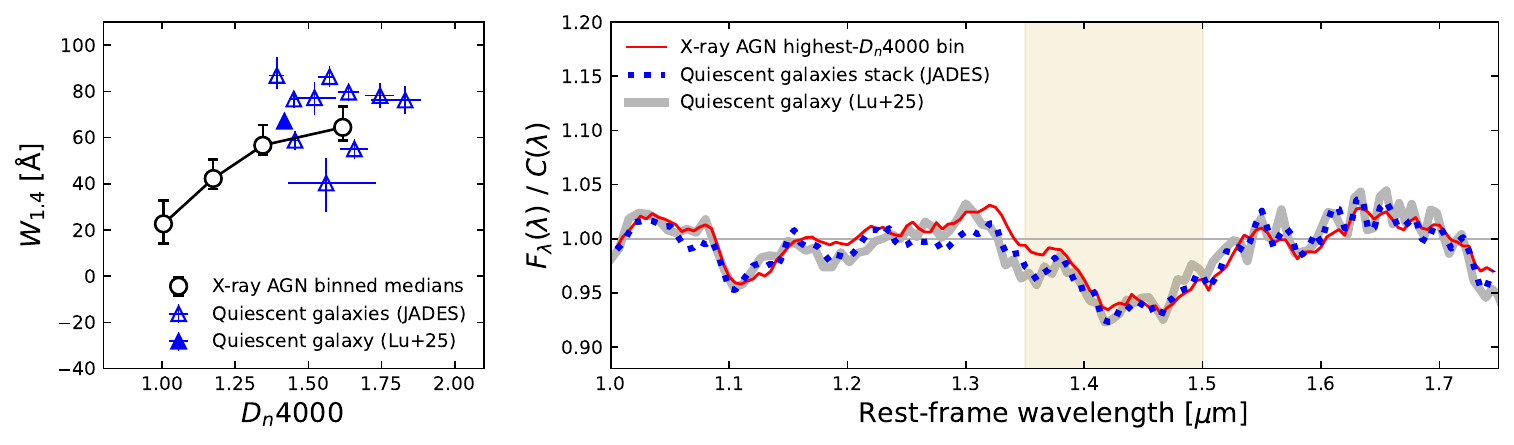}
\caption{
Comparison of the $1.4\,\mu{\rm m}$ absorption in X-ray AGN and quiescent galaxies. Left: $W_{1.4}$ as a function of $D_n4000$ for the quiescent comparison sample (open blue triangles) and D36123 from \citet{Lu25} (filled blue triangle). Open black circles show the binned medians of the X-ray-selected AGN sample from Figure~\ref{fig:relations}. Only comparison galaxies with valid $D_n4000$ measurements are shown. Right: Continuum-normalized median spectrum of the 15 quiescent comparison galaxies (blue dotted line), compared with the highest-$D_n4000$ X-ray AGN stack (red solid line) and D36123 (thick gray line). All spectra are processed using the same continuum normalization procedure. The shaded region marks the interval used to measure $W_{1.4}$.
\label{fig:quiescent_comparison}}
\end{figure*}

\section{Stellar interpretation}\label{sec:stellar}

The increase of $W_{1.4}$ with $D_n4000$ and the corresponding evolution of the stacked spectra suggest that the broad $1.4\,\mu{\rm m}$ depression is closely connected to the host stellar population. We therefore first test whether ordinary stellar populations can reproduce the observed strength and spectral profile of the feature, and then consider how an additional AGN continuum may modify its observed amplitude.

\subsection{Stellar-population models}\label{subsec:ssp_model}

We measure $W_{1.4}$ from simple stellar population (SSP) spectra generated with three commonly used population-synthesis models: BC03 \citep{BruzualCharlot2003}, C09 \citep{Conroy09}, and M05 \citep{Maraston05}. 
These SSP spectra are based on different stellar spectral libraries, whose intrinsic NIR resolutions are not always well defined. The three model grids used here have the same wavelength sampling, with a typical step of 50\,\AA\ around 1.4\,$\mu m$.
Assuming Nyquist sampling (i.e., a resolution element sampled by two steps), this corresponds to a nominal resolving power of $R\sim140$. 
To facilitate comparison with the PRISM observations ($R\sim40$--200 at rest-frame 1.4\,$\mu m$), we additionally smooth all three SSP grids using a Gaussian kernel with a nominal resolving power of $R=100$, before applying the same wavelength masks, continuum fitting, and EW measurement procedure. Tests with different smoothing kernels ($R=50$--200) show that the resulting variations in $W_{1.4}$ are generally small (around a few \AA) compared with the observed range. Thus, while the smoothing does not provide an exact resolution match, the main SSP comparison is not strongly affected by the adopted smoothing scale.

Figure~\ref{fig:ssp} shows the resulting $W_{1.4}$ as a function of SSP age for solar ($Z=0.02$) and super-solar metallicities ($Z=0.05$ for BC03, and $Z=0.04$ for M05, C09).
Ordinary stellar populations are able to reproduce the absorption strengths observed in the X-ray-selected sample. All three model families reach $W_{1.4}\sim60$--$70$\,\AA, comparable to the highest-$D_n4000$ stack, over at least part of their parameter space. The models also reproduce the broad profile of the depression around $1.4\,\mu{\rm m}$ (a comparison with an M05 SSP is shown as the dashed curve in Figure~\ref{fig:stack}), supporting a predominantly stellar origin for the feature.

The detailed predictions, however, differ substantially. The relatively TP-AGB-poor BC03 models generally produce weaker absorption and reach the observed high-$W_{1.4}$ regime mainly at super-solar metallicity and at ages $\gtrsim1$\,Gyr. M05, which assigns a stronger contribution to TP-AGB stars at intermediate ages, produces substantial absorption over a broader age range.
Interestingly, C09 predicts even stronger 1.4\,$\mu m$ absorption than M05 at intermediate ages, despite generally assigning a smaller contribution to TP-AGB stars. This indicates that $W_{1.4}$ does not simply trace the total TP-AGB luminosity contribution, but is also sensitive to the detailed stellar spectra and their weighting in the integrated population.

This is partly because $W_{1.4}$ measures a specific blend of molecular structure. Cool oxygen-rich stars can contribute strong H$_2$O absorption, while carbon-rich evolved stars contribute CN and other molecular bands in the same wavelength region. The resulting feature therefore depends on the detailed temperature distribution and spectral/chemical properties of the cool stars, as well as on the stellar libraries adopted by each population-synthesis model. Differences in the broad NIR continuum can further modify the measured absorption strength, as $W_{1.4}$ is defined relative to a smooth fitted continuum. At ages where molecular absorption becomes strong over a large fraction of the NIR spectrum, the continuum itself becomes increasingly structured, and the fitted continuum can partially absorb changes in the broad spectral shape. The measured $W_{1.4}$ should therefore be regarded as an empirical characterization of the $1.4\,\mu{\rm m}$ depression rather than a direct measurement of the total molecular opacity. 

However, regardless of the model adopted, the $W_{1.4}$ depth observed in the X-ray selected AGN sample indicates that these accreting black holes are hosted in evolved galaxies, with ages ranging from a few hundreds Myr to about 1~Gyr, or more. This is further confirmed by the comparison with quiescent galaxies in the next section.

\subsection{Comparison with quiescent galaxies} \label{subsec:quiescent}

We further examine the $1.4\,\mu{\rm m}$ absorption in galaxies without detected X-ray activity, using the 15 low-sSFR galaxies described in Section~\ref{subsec:sample} and the quiescent galaxy D36123 from \citet{Lu25} as empirical stellar references.

All 15 comparison galaxies show positive absorption EWs, ranging from 35 to 87\,\AA\ with a median of 67\,\AA. As shown in the left panel of Figure~\ref{fig:quiescent_comparison} (similar to the left panel of Figure~\ref{fig:relations}), those with reliable $D_n4000$ measurements broadly overlap with the X-ray AGN at larger $D_n4000$, where the host stellar continuum is expected to be more prominent.

The right panel compares the continuum-normalized spectra of the highest-$D_n4000$ X-ray stack, the 15-galaxy quiescent stack, and D36123 ($z=1.082$). \citet{Lu25} interpreted the rich NIR molecular absorption spectrum of D36123 as evidence for a substantial contribution from evolved stars, including TP-AGB stars. The close agreement between D36123 and our independently selected quiescent-galaxy stack shows that its broad $1.4\,\mu{\rm m}$ absorption is not peculiar to this individual galaxy, but is also present in other quiescent systems. The similarity to the X-ray AGN stack further supports a common stellar origin for the feature, with $W_{1.4}\sim60$--$70$\,\AA\ emerging as a characteristic reference across these samples.

\subsection{Possible effects of AGN dilution}\label{subsec:agn_dilution}
Even if the $1.4\,\mu{\rm m}$ feature is primarily stellar in origin, its observed strength can be modified by a non-stellar AGN continuum. Across this wavelength range, emission from the accretion disk and hot dust is expected to be comparatively smooth and would reduce the contrast of molecular absorption intrinsic to the host stellar population. In the simple limit of a locally featureless AGN continuum,
\begin{equation}
W_{\rm obs}\simeq W_{\star}
\frac{F_{\star,\rm cont}}
     {F_{\star,\rm cont}+F_{\rm AGN,cont}}
= W_{\star}(1-f_{\rm AGN,1.4}),
\end{equation}
where $W_{\star}$ is the intrinsic stellar absorption strength and $f_{\rm AGN,1.4}$ is the AGN fraction of the local continuum around $1.4\,\mu{\rm m}$. Thus, even a moderate AGN contribution can substantially reduce the observed absorption depth without changing the underlying stellar population. 

The anti-correlation between $W_{1.4}$ and intrinsic X-ray luminosity shown in Figure~\ref{fig:relations} may suggest such a dilution sequence. However, $L_X$ and $D_n4000$ are themselves anti-correlated, and the apparent $W_{1.4}$--$L_X$ relation is not independent of this covariance. We therefore do not find robust evidence that X-ray luminosity directly regulates the observed absorption strength. Nevertheless, this does not rule out AGN dilution. The intrinsic X-ray luminosity traces the overall nuclear power rather than the AGN continuum fraction specifically at $1.4\,\mu{\rm m}$, and the X-ray-to-NIR SED exhibits substantial source-to-source variation \citep[e.g.,][]{Hopkins07,Shang11}. In addition, the observed anti-correlation between $D_n4000$ and $L_X$ may itself reflect a combination of host-population differences and dilution of the optical break by the AGN continuum. The present data therefore do not provide a reliable source-by-source estimate of $f_{\rm AGN,1.4}$. 
We consequently treat AGN dilution as a plausible secondary effect, which may become more prominent in the most luminous X-ray AGN, hence explaining the more significant drop of $W_{1.4}$ at the highest $L_X$ in Figure~\ref{fig:relations}. 

\section{Comparison with LRDs}\label{sec:lrd_comparison}

\begin{deluxetable*}{lCccCl} \label{tab:lrd_comparison}
\tablecaption{Published low-redshift LRDs with rest-frame $1.4\,\mu{\rm m}$ coverage}
\tablehead{
\colhead{ID} &
\colhead{$z$} &
\colhead{reference} &
\colhead{absorption classification}  &
\colhead{$W_{1.4}\,[\rm \AA]$} &
\colhead{comment}}
\startdata
JADES-GN-28074 & 2.273 &  (1) & non-detection  & $-5\pm5$ & the ``Rosetta Stone" \\
CAPERS-EGS-212932 & 2.286  & (1) & non-detection & $-1\pm45$ & \\
WIDE-EGS-2974 & 2.319 & (1) & strong absorption & $205\pm40^\dagger$  & affected by MSA short$^\dagger$ \\
UNCOVER-A2744-20698 & 2.417 & (1) & weak absorption& $143\pm 10^\ddagger$  & reduction-dependent$^\ddagger$\\
NEXUS-10687 & 2.346 & (2) & non-detection & $10\pm22$ &\\
\enddata
\tablecomments{(1)\citealt{Wang2026}; (2)\citealt{Pan2026}. $\dagger$ See Appendix~\ref{app:reduction}; $\ddagger$ See \cite{catone_2026} and Appendix~\ref{app:reduction}.}
\end{deluxetable*}

LRDs with correct redshift window and usable NIRSpec coverage of the rest-frame $1.4\,\mu{\rm m}$ region remain rare. Local LRDs with ground-based near-IR spectra are also difficult to analyse in this context, as the 1.4$\mu$m absorption feature coincides with the deep absorption of the earth's atmosphere. So far, we have collected five previously published LRDs at intermediate redshifts for which the available PRISM spectra allow a direct application of the $W_{1.4}$ measurement,
as used in our X-ray-selected sample.
Four are the objects discussed in \citet{Wang2026}, two of which were reported to show broad absorption around $1.4\,\mu{\rm m}$, while the other two showed no strong absorption feature. The fifth source is NEXUS-10687 from \citet{Pan2026}, for which no significant absorption was found. The redshifts, absorption classification, and our measurements are summarized in Table~\ref{tab:lrd_comparison}. 

For consistency, we measure $W_{1.4}$ from the publicly available DJA spectra for all five sources, using the same method adopted for the X-ray sample. For the four \citet{Wang2026} objects, these are also the spectra used in their original analysis. Our measurements of the two LRD with absorption agree qualitatively with their work
: both WIDE-EGS-2974 and UNCOVER-A2744-20698 are detected, and the former shows a stronger absorption feature. They yield $W_{1.4}=205\pm40$ and $143\pm10$\,\AA, respectively, substantially higher than the characteristic absorption strengths found in our X-ray-selected AGN and quiescent-galaxy samples, and approach or exceed the upper range predicted by the SSP models considered in Section~\ref{subsec:ssp_model}(Figure~\ref{fig:ssp}).

However, we note that these two large $W_{1.4}$ values are sensitive to data quality and reduction. For WIDE-EGS-2974, the individual NIRSpec exposures reveal that the observation was affected by a bright MSA short, whose glow falls on the NRS2 detector at the observed wavelengths of the putative $1.4\,\mu$m feature and redward of it (Figure~\ref{fig:short}). The glow is present in all three exposures, but since it is fixed on the detector, while the source moves between nod positions, it enters each spectral trace differently, and the trace of exposure 00003 runs directly through it. 
As a consequence, the three exposures, which agree to within $\approx7\%$ below $4.3\,\mu$m once each is anchored to the F277W and F356W photometry, diverge by up to 20--40\% redward of $4.6\,\mu$m, with exposure 00003 (the one where the object's spectrum falls onto the MSA glow) systematically the faintest (i.e. showing the deepest absorption).
Since the source is well centered in the open shutter in all three exposures, these differences are unlikely to arise from slit losses, and they instead reflect the varying contamination by the glow due to the MSA short. This issue is discussed in greater detail in Appendix~\ref{app:reduction}. We therefore do not regard the large $W_{1.4}$ measured from the DJA spectrum as a secure astrophysical absorption measurement.

UNCOVER-A2744-20698 presents a different issue. The source lies behind the core of Abell~2744, close to bright cluster members and embedded in intracluster light, where background subtraction is particularly delicate, and the pronounced trough seen in the DJA spectrum is substantially reduced in independent reductions of the same data. \citet{catone_2026} compared the DJA spectrum with their own reductions and finding a feature much shallower than reported by \cite{Wang2026}(see their Section~3.2 and Appendix~A). Moreover, the NIRCam photometry is flat over the same wavelength range, with F444W, F460M, and F480M consistent to within 2\%, so that the broad depression is largely removed once the spectrum is recalibrated to the photometry. We refer to \citet{catone_2026} for a detailed discussion of this source.
We also performed an independent reduction of the archival exposures (Appendix\ref{app:reduction}), obtaining $W_{1.4}=-10\pm10$ \AA, consistent with no significant absorption under our definition. While the two studies use different absorption indices and their measurements cannot be directly compared, both indicate that the originally reported strong absorption is not robust against changes in the spectral reduction.

The remaining three objects provide useful counterexamples. In particular, JADES-GN-28074, the ``Rosetta Stone'' LRD at $z=2.273$ \citep{Juodzbalis24}, has the lowest redshift and the highest S/N in this comparison. Its continuum is essentially flat across the wavelength interval used to measure $W_{1.4}$, providing the strongest non-detection constraint, $W_{1.4}=-5\pm5$\,\AA. CAPERS-EGS-212932 and NEXUS-10687 likewise show no significant detection of absorption. Strong $1.4\,\mu{\rm m}$ absorption therefore does not appear to be a ubiquitous property of the currently accessible low-redshift LRD population.

The present comparison is nevertheless limited by the very small number of LRDs with adequate rest-frame NIR coverage. Reliable measurement of the broad $1.4\,\mu{\rm m}$ feature requires sufficient spectral coverage beyond the feature to constrain the local continuum, favoring relatively low-redshift sources. In contrast, spectroscopic characterization of the V-shaped UV--optical LRD continuum becomes easier at higher redshift. The overlap in which both regimes are well sampled by a single NIRSpec/PRISM spectrum is therefore narrow. Moreover, for the currently accessible objects the $1.4\,\mu{\rm m}$ region lies close to the long-wavelength end of the PRISM spectrum, where the available continuum baseline is reduced and wavelength-dependent instrumental or reduction systematics become increasingly important.

Larger samples of lower-redshift LRDs would therefore provide a valuable test of whether unusually strong $1.4\,\mu{\rm m}$ absorption is intrinsic to any subset of the population. With the currently available data, the two strongest reported features are sensitive to instrumental artifacts or spectral reduction issues, whereas the high S/N Rosetta Stone LRD shows no measurable absorption. Together with the stellar-population baseline established by our X-ray-selected AGN sample, these results caution against interpreting a $1.4\,\mu{\rm m}$ depression alone as evidence for an additional exceptionally cool component. 
If future higher-quality spectra confirm $W_{1.4}\gtrsim100$--200\,\AA\ in LRDs, such strengths would require either stellar populations occupying the more extreme regions of SSP parameter space or an additional very cool component, and the distinction could be tested through the detailed molecular-band profile.

\section{Summary}\label{sec:summary}

We investigate the broad rest-frame $1.4\,\mu{\rm m}$ absorption feature in 126 X-ray-selected AGN at $0.3<z<2.3$ observed with JWST/NIRSpec PRISM. By comparing the absorption strength with stellar-population diagnostics, SSP models, quiescent galaxies, and published LRD spectra, we examine the origin of this previously little-explored NIR feature. Our main findings are summarized below.

\begin{enumerate}

\item The $1.4\,\mu{\rm m}$ absorption is detected across a broad range of X-ray-selected AGN hosts and shows a strong dependence on their optical spectral properties. Its EW correlates with $D_n4000$ ($r_s=0.65$), while median stacked spectra show a progressively deeper absorption feature toward stronger optical breaks, reaching characteristic values of $W_{1.4}\sim60$--$70$\,\AA. This establishes the broad $1.4\,\mu{\rm m}$ absorption as a commonly observed feature associated with the stellar populations of X-ray selected AGN host galaxies at high redshift.

\item Ordinary stellar populations can reproduce both the characteristic absorption strength and broad spectral profile. The BC03, C09, and M05 SSP models all reproduce $W_{1.4}\sim60$--$70$\,\AA\ in some regions of their parameter space, although their predicted age and metallicity dependence differs substantially. An independent comparison with 15 low-sSFR galaxies and a high-S/N quiescent galaxy from \citet{Lu25} reveals similar absorption strengths and spectral shapes. Together, these comparisons support a predominantly stellar origin, especially associated with evolved stellar populations, and establish $W_{1.4}\sim60$--$70$\,\AA\ as a characteristic empirical scale for the observed feature. 

\item Regardless of the stellar population models adopted, our results indicate that the X-ray selected AGN at high-redshift are hosted in more mature galaxies containing evolved stellar population, with ages ranging from a few 100~Myr, up to about a Gyr.

\item The observed absorption strength also shows a weaker anti-correlation with X-ray luminosity, but this relation disappears after controlling for $D_n4000$. Nevertheless, a smooth AGN continuum could dilute stellar molecular absorption (and the $D_n4000$), especially in the most luminous AGN of our sample.

\item Applying the same measurement to five published intermediate redshift LRDs, we find two strong absorption features and three non-detections, with JADES-GN-28074 (the Rosetta Stone) providing the strongest constraint. However, the two large EWs are affected by instrumental artifacts or reduction systematics and cannot currently be established as secure measurements. The available LRD spectra do not demonstrate absorption that requires an additional exceptionally cool component beyond ordinary stellar populations or simple AGN continua.

\end{enumerate}


Our results demonstrate the feasibility of studying rest-frame NIR stellar absorption features statistically in AGN hosts, opening opportunities for similar investigations in larger samples of quiescent and post-starburst galaxies. 
Combining NIR absorption features with established optical stellar-population diagnostics will help test the uncertain treatment of evolved stars in population-synthesis models and improve our understanding of recent SFHs. 
The detection of these features in X-ray-selected AGN also highlights their potential for tracing the recent SFHs of active galaxies, offering a complementary approach to investigating the connection between black-hole activity and galaxy quenching.

\begin{acknowledgments}

This work is sponsored by the National Key R\&D Program of China for grant No.\ 2022YFA1605300 and the National Nature Science Foundation of China (NSFC) grants No.\ 12273051. 
YL acknowledges support from the Chinese Academy of Sciences President's International Fellowship Initiative (grant no. 2022VMB0004) and the China Scholarship Council.
RM acknowledge support by the Science and Technology Facilities Council (STFC), the ERC through Advanced Grant 695671 “QUENCH”, the UKRI Frontier Research grant RISEandFALL and also funding from a research professorship from the Royal Society.
LGDH and CM are supported by the UK Research and Innovation (UKRI) Grant UKRI1197 of the Science and Technology Facilities Council (STFC).  
PR acknowledges support from the University of Texas at Austin Cosmic Frontier Center.
Support for this work is also partly provided by the Extra Galactic Group in Cambridge and NAOC/CASSACA.

This work is based on observations made with the NASA/ESA/CSA James Webb Space Telescope.
The data were obtained from the Mikulski Archive for Space Telescopes at the Space Telescope Science Institute, which is operated by the Association of Universities for Research in Astronomy, Inc., under NASA contract NAS 5-03127 for JWST. These observations are associated with programs 1180, 1181, 1207, 1210, 1211, 1212, 1213, 1215, 1286, 1345, 1810, 1914, 2198, 2565, 2674, 2750, 3215, 3543, 3567, 4233, 4318, 4762, 5224, 6368, and 6541. We thank the teams responsible for designing and executing these public JWST programs and for making the data available through MAST and the DJA.
This research also made use of data obtained from the Chandra Data Archive and the Chandra Source Catalog, both provided by the Chandra X-ray Center (CXC).
\end{acknowledgments}

\vspace{5mm}
\facilities{JWST (NIRSpec), Chandra}

\software{Python, \texttt{numpy} \citep{numpy}, \texttt{scipy} \citep{2020SciPy-NMeth}, \texttt{astropy} \citep{astropy:2022}, \texttt{matplotlib} \citep{matplotlib},  \texttt{msaexp} \citep{msaexp}}

\appendix
\restartappendixnumbering 

\section{Properties from \texttt{Prospector}}\label{app:prospector}
\begin{figure*} 
\centering
\includegraphics[width=0.9\textwidth]{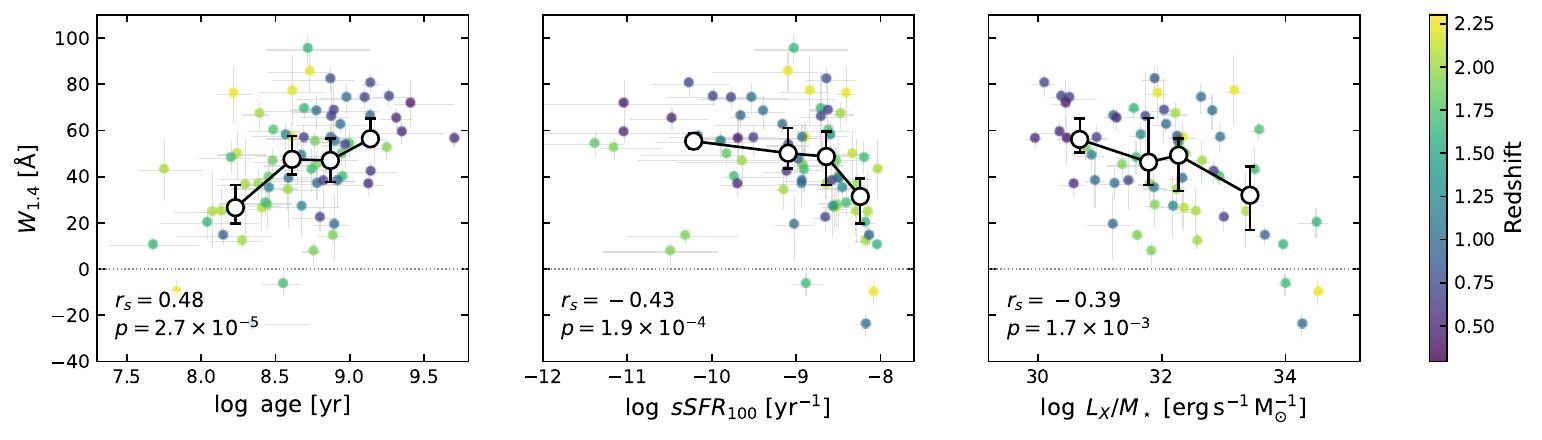}
\caption{
Dependence of $W_{1.4}$ on \texttt{Prospector}-derived host properties and $L_X/M_\star$.
\label{fig:prospector}}
\end{figure*}

We use the JADES stellar population catalog by \citet{Duan26}, who used the \texttt{Prospector} SED modeling code to infer galaxy properties by fitting flexible stellar population models to HST, JWST/NIRCam, and JWST/MIRI photometry. The models have 18 free parameters, including stellar mass, star formation history, stellar and gas phase metalicity, dust attenuation and emission, and AGN emission. Redshift are fixed to spectroscopic redshift whenever available. We refer readers to \citet{Duan26} for the exact model and prior setup. We use these measurements in the CDF-N and CDF-S fields as a model-dependent consistency check on the interpretation based on the directly measured $D_n4000$ index. We positionally match them to our X-ray/NIRSpec sample. This yields 63 sources with estimates of mass-weighted stellar age, stellar mass, and the specific star-formation rate averaged over 100 Myr.
Figure~\ref{fig:prospector} shows that stronger $W_{1.4}$ is associated with older mass-weighted stellar ages ($r_s=0.48$) and lower ${\rm sSFR}_{100}$ ($r_s=-0.43$). Both trends remain significant after controlling for redshift. Their qualitative agreement with the directly measured $D_n4000$ relation provides an independent, although model-dependent, consistency check that the $1.4\,\mu{\rm m}$ feature is linked to host stellar-population properties.

We also examine $L_X/M_\star$, which provides a crude measure of AGN activity relative to the host galaxy. The anti-correlation with $W_{1.4}$ is comparable in strength to that seen with $L_X$, but remains broad and correlated with $D_n4000$, reinforcing that neither quantity provides a direct estimate of the AGN continuum fraction at $1.4\,\mu{\rm m}$.

\section{Data issues of the two LRDs: WIDE-EGS-2974 and UNCOVER-A2744-20698}\label{app:reduction}

\begin{figure*} 
\centering
\includegraphics[width=0.75\textwidth]{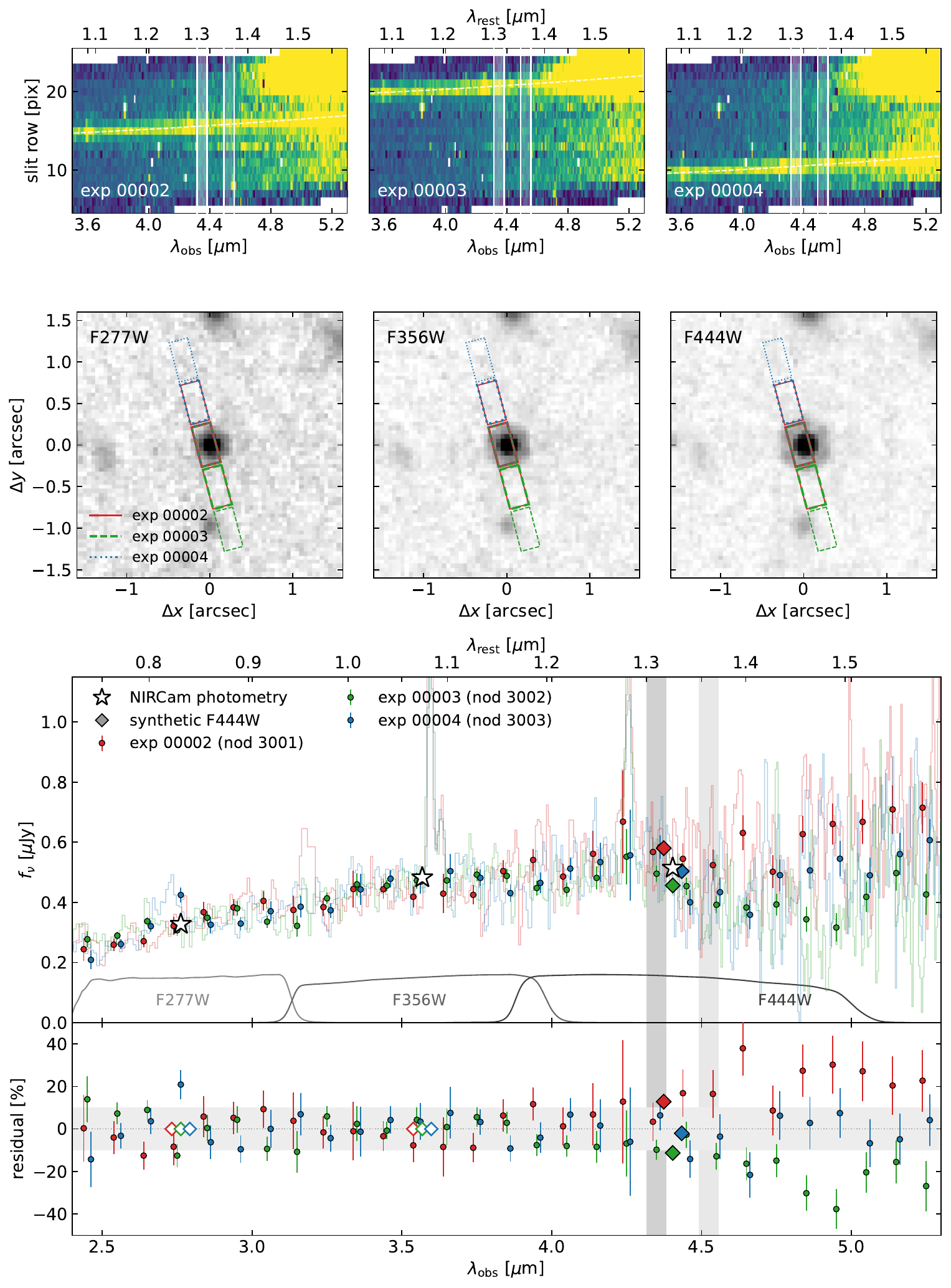}
\caption{The MSA short in the NIRSpec/PRISM observation of WIDE-EGS-2974. Top row, raw 2D spectra of the three exposures (00002, 00003, and 00004, one per nod position) at observed wavelengths 3.5--5.3\,$\mu$m. The dashed line marks the fitted trace of the source in each exposure, and the white bands mark the continuum and absorption windows used for the water index defined by \citet{Wang2026}.
The glow produced by the short is fixed on the detector (upper right), while the source moves between nod positions, so that it crosses the trace only in exposure 00003. Middle row, NIRCam F277W, F356W, and F444W cutouts with the three-shutter slitlet of each exposure overlaid, showing that the source is well centered in all three exposures. Bottom panels, the three nod-subtracted spectra, each anchored to the F277W and F356W photometry, shown at native sampling (thin lines) and in 0.1\,$\mu$m bins excluding emission lines (circles), together with the NIRCam photometry (stars) and the synthetic F444W flux of each exposure (diamonds). The lower panel shows the binned spectra relative to the mean of the three exposures and the synthetic photometry relative to the measured photometry (open diamonds for F277W and F356W, matched by construction, filled diamonds for F444W). The exposures agree to within $\approx7\%$ below $4.3\,\mu$m but diverge by up to 20--40\% at longer wavelengths, where exposure 00003, whose trace runs through the glow, is systematically the faintest.}
\label{fig:short}
\end{figure*}

Figure~\ref{fig:short} shows the three PRISM exposures of WIDE-EGS-2974 individually. The observation consists of three exposures taken at different nod positions within a three-shutter slitlet, so that the spectral trace falls on a different detector row in each exposure (rows 15, 20, and 10 for exposures 00002, 00003, and 00004, respectively). All exposures are affected by a glow produced by an MSA short, whose position is (obviously) 
fixed on the detector and occupies rows 19--25 at the red end of NRS2, where it becomes dominant at $\lambda_{\rm obs}\gtrsim4.6\,\mu$m. As a consequence, only the trace of exposure 00003 runs through the glow. Within its extraction aperture, the glow amounts to $\approx10$--30\% of the source flux in the continuum and absorption windows of the $1.4\,\mu$m feature, it is comparable to the source at $\approx4.6\,\mu$m, and it exceeds it by a factor of 2--6 beyond $4.7\,\mu$m, compared with at most $\approx0.3$--0.7 in the other two exposures. In a nod-subtracted spectrum, the glow cancels only if it is identical in all frames, and any frame-to-frame variation leaves a residual that, relative to the source, is several times larger in exposure 00003 than in the other two. To compare the three exposures independently of flux calibration, we anchored each of them to the NIRCam F277W and F356W photometry with its own linear correction. The three spectra then agree to within $\approx7\%$ below $4.3\,\mu$m, but they diverge redward of $\approx4.5\,\mu$m. Exposure 00003, whose trace crosses the glow, is the one that shows the depression, lying 15--40\% below the mean of the three exposures at 4.6--5.3\,$\mu$m and declining by $\approx35\%$ between the continuum window and 4.8--5.0\,$\mu$m, whereas over the same range exposure 00002 rises by $\approx15\%$ and exposure 00004 remains nearly flat. 
The depression redward of $\approx4.5\,\mu$m is found only in the exposure affected by the glow. Summarizing, the previously reported depression at $\lambda >4.5\mu m$ in WIDE-EGS-2974 (and claimed to be associated with water absorption) does not seem confirmed; it is likely that the previous claim was affected by the MSA short.
We note that F444W is the only NIRCam band available for this source beyond $4\,\mu$m, and its broad bandpass averages over both windows of the feature and the region where the exposures diverge. Medium-band imaging in F460M and F480M, which would trace the continuum precisely where the glow dominates, is not available, so that the true shape of the continuum at these wavelengths cannot be independently established.

For UNCOVER-A2744-20698, \citet{catone_2026} have presented a detailed investigation of the reduction-dependent 1.4 $\mu$m absorption feature. Here we describe our separate reduction of the archival NIRSpec exposures, which provides an additional, independent check using our defined absorption index.
We retrieved the 18 individual Stage-2 calibrated exposures through MAST, together with the MSA metadata. The archive exposures were processed with JWST pipeline v3.0.0 and CRDS context \texttt{jwst\_1584.pmap}. Their headers report completed Stage-2 background subtraction and skipped MOS master-background subtraction. We extracted source 20698 from slitlet 78 and combined the exposures using \texttt{msaexp v0.9.17}. The archive classified the source as extended and applied the uniform-source path-loss correction. We performed no additional nod differencing or global-sky subtraction and disabled the cross-exposure common-pixel mask. We retained the archive bar-shadow correction, applied the pipeline and \texttt{msaexp} bad-pixel masks and trace-outlier rejection, fitted the spectral trace, and combined the 18 exposures in two groups of nine. The spectra were drizzled with default parameters (\texttt{oversample=16}, \texttt{pixfrac=0.8}, \texttt{wave\_sample=1.05}, \texttt{ny=13}), with path-loss handling enabled during extraction, to produce the final 2D and 1D spectra. 
The resulting spectrum does not show evidence for 1.4$\mu m$ absorption, with an equivalent width consistent with zero ($W_{1.4}=-10\pm10$\,\AA). This is consistent with the analysis by \cite{catone_2026}, who find a feature much shallower than reported by \cite{Wang2026}, and consistent with ordinary stellar populations. We refer to  \cite{catone_2026} for a more in depth analysis.

\bibliography{reference}{}
\bibliographystyle{aasjournal}
\end{CJK*}
\end{document}